\documentclass[sigconf,nonacm,10pt,natbib=false]{acmart}
\usepackage{cite}

\fancypagestyle{preprint}{\fancyhf{}\fancyfoot[C]{\normalsize\thepage}}

\hypersetup{keeppdfinfo}
\makeatletter
\AddToHook{cmd/hyxmp@parse@acmart/after}{%
  \hypersetup{pdfpublisher={},pdfpubtype={},pdfvolumenum={},pdfissuenum={}}}
\newcommand{\bstctlcite}[1]{\immediate\write\@auxout{\string\citation{#1}}}
\makeatother

\begin{document}
\hyphenation{InnoDB Masstree DuckDB Perseus OceanBase TiFlash}

\bstctlcite{IEEEexample:BSTcontrol}

\title{Helios: A Fast, Fresh, and Fault-Tolerant \mbox{MySQL-Compatible HTAP System}}

\author{Masahide Fukuyama}
\affiliation{\institution{Keio University}\city{Fujisawa}\country{Japan}}
\email{massa5101@keio.jp}

\author{Yusuke Miyazaki}
\affiliation{\institution{Keio University}\city{Fujisawa}\country{Japan}}
\email{miyayu@keio.jp}

\author{Sho Nakazono}
\affiliation{\institution{LY Corporation}\city{Tokyo}\country{Japan}}
\email{nikezono@gmail.com}

\author{Hideyuki Kawashima}
\affiliation{\institution{Keio University}\city{Fujisawa}\country{Japan}}
\email{river@sfc.keio.ac.jp}

\begin{abstract}
A hybrid transactional/analytical processing (HTAP) system should scale both transactions and analytics, keep both strictly serializable, make committed updates visible to subsequent analytics, and remain compatible with a widely used DBMS.
Single-node systems bound capacity to one server, whereas primary-replica and partitioned systems give up strong consistency, data freshness, or DBMS compatibility.
We present Helios, which places unmodified MySQL query nodes over one shared storage server that validates transactions at commit time via epoch-based optimistic concurrency control and resolves statement-level read plans in one RPC to avoid per-row round trips.
Analytical queries run on DuckDB over one PAX layout either in place on storage or on analytical query nodes' incrementally updated PAX copies, reading a fresh, consistent view of the data via on-demand epoch images under strict serializability.
Eight query nodes reach 158,317~txn/s \mbox{TPC-C} goodput, $5.83\times$ one node, and on TPC-H SF~10 Helios is $2.9\times$ faster than TiDB with TiFlash on an identical single machine.
Attendees scale query nodes, toggle read plans, move DuckDB under a freshness probe, and kill the Raft leader.
The code is available at \href{https://github.com/Noxy3301/helios}{github.com/Noxy3301/helios}.
\end{abstract}


\maketitle
\pagestyle{preprint}\thispagestyle{preprint}

\section{Introduction}\label{sec:intro}

Many applications require both online transaction processing (OLTP) and online analytical processing (OLAP) on the same up-to-date data for timely decision-making.
However, when analytical queries run directly on an OLTP database, large scans, joins, and aggregations compete with transactions for CPU, caches, and memory bandwidth, lowering OLTP throughput and increasing latency.
A separate data warehouse avoids this interference, yet requires maintaining two systems and an ETL pipeline whose periodic refreshes leave analytical data stale, motivating HTAP systems that serve both in one DBMS~\cite{kemper2011hyper,huang2020tidb,wang2023polardbimci,song2025perseus,gubner2025hermes}.

Distributed HTAP systems partition tables across nodes to scale storage capacity and write throughput beyond one machine or across regions~\cite{huang2020tidb,yang2022oceanbase,song2025perseus}, yet many workloads require neither geo-distribution nor multi-node storage capacity.
In the Amazon Redshift fleet, 98\% of tables have fewer than a billion rows~\cite{vanrenen2024redset}, and 99.9\% of queries in a Snowflake trace scan less than 1~TB~\cite{vanrenen2023cab}.
Modern servers hold terabytes of memory and storage, so many such workloads fit on one server without partitioning, avoiding cross-partition transaction coordination and network data transfers~\cite{gubner2025hermes}.
For these workloads, an HTAP system should meet four requirements at once:
\begin{list}{}{\setlength{\leftmargin}{0pt}\setlength{\itemindent}{0pt}\setlength{\topsep}{1.5pt}\setlength{\itemsep}{0.5pt}\setlength{\parskip}{0pt}}
  \item \textbf{(1)~Scalability:} OLTP and OLAP compute scale with demand.
  \item \textbf{(2)~Strong consistency:} transactions and analytical queries are strictly serializable~\cite{papadimitriou1979serializability,corbett2012spanner}.
  \item \textbf{(3)~Data freshness:} committed updates are immediately visible to every subsequent analytical query.
  \item \textbf{(4)~Compatibility:} existing applications and tools for a widely used DBMS such as MySQL work without modification.
\end{list}

\begin{table*}[t]
  \centering
  \caption{HTAP systems and the four requirements of Section~\ref{sec:intro}.}
  \label{tab:comparison}
  \setlength{\tabcolsep}{0pt}
  \renewcommand{\arraystretch}{1.06}
  \normalsize
  \begin{tabular*}{\textwidth}{@{\extracolsep{\fill}}lllll@{}}
    \toprule
    \textbf{System} & \textbf{Scalability} & \textbf{Consistency} & \textbf{Freshness} & \textbf{Compatibility} \\
    \midrule
    HyPer~\cite{kemper2011hyper} & $\times$ 1 node & $\triangle$ snapshot & $\triangle$ per session & $\times$ SP \\
    \addlinespace[1.5pt]
    Hermes~\cite{gubner2025hermes} & $\triangle$ read-only & $\triangle$ snapshot & \checkmark\ read wait & \checkmark\ MySQL \\
    AlloyDB~\cite{alloydb2026} & $\triangle$ read-only & $\triangle$ primary & $\triangle$ replica lag & \checkmark\ PG fork \\
    PolarDB-IMCI~\cite{wang2023polardbimci} & $\triangle$ read-only & $\times$ SI & \checkmark\ read wait & \checkmark\ MySQL fork \\
    \addlinespace[1.5pt]
    TiDB+TiFlash~\cite{huang2020tidb} & \checkmark\ compute + data & $\times$ SI & \checkmark\ read wait & $\triangle$ MySQL-like \\
    OceanBase~\cite{yang2022oceanbase} & \checkmark\ compute + data & $\times$ RC, SI & \checkmark\ leader read & $\triangle$ MySQL-like \\
    Perseus~\cite{song2025perseus} & \checkmark\ compute + data & $\triangle$ RSS & \checkmark\ read wait & $\times$ SP \\
    Spanner~\cite{corbett2012spanner,spanner_col2026} & \checkmark\ compute + data & \checkmark & \checkmark & $\triangle$ partial PG \\
    \midrule
    \textbf{Helios} & \textbf{\checkmark\ compute} & \textbf{\checkmark} & \textbf{\checkmark} & \textbf{\checkmark\ MySQL} \\
    \bottomrule
  \end{tabular*}\\[1.5pt]
  \raggedright\normalsize
  \checkmark: satisfied; $\triangle$: partially satisfied; $\times$: not satisfied. compute: added nodes run read-write and analytical queries; read-only: added nodes run only read-only queries; data: tables are partitioned; RC: read committed; SI: snapshot isolation; RSS: regular sequential serializability; snapshot: analytical queries read a consistent snapshot, with no strict serializability claim; PG: PostgreSQL; SP: stored procedures; MySQL-like: own SQL layer that reimplements MySQL.
\end{table*}

\begin{figure*}[t]
  \centering
  \includegraphics[width=\textwidth]{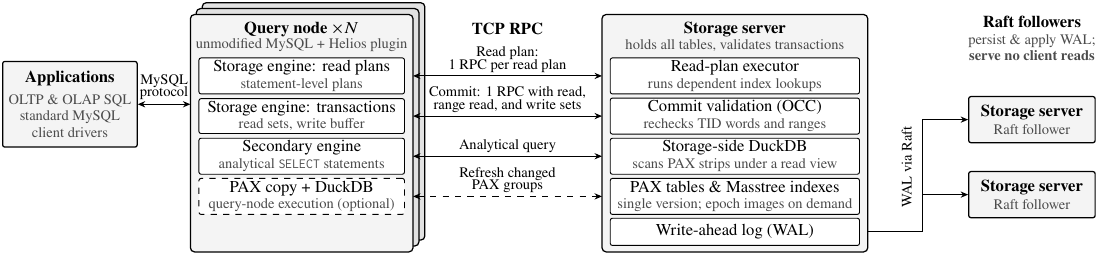}
  \caption{Helios architecture: $N$ query nodes share one storage server. Dashed parts are used only with query-node execution.}
  \label{fig:arch}
\end{figure*}

Existing HTAP architectures satisfy subsets of these requirements, yet none meets all four at once (Table~\ref{tab:comparison}).
\emph{Single-node systems} such as HyPer~\cite{kemper2011hyper} analyze data on the OLTP server, cannot scale beyond it, read one snapshot per session, and require precompiled stored procedures.
\emph{Primary-replica systems}~\cite{alloydb2026,wang2023polardbimci,gubner2025hermes} fork or extend PostgreSQL or MySQL and scale analytics across read-only replicas, but write transactions stay on one primary, and asynchronous log shipping causes these replicas to lag and return stale reads unless queries wait for replay or run on the primary; PolarDB-IMCI offers snapshot isolation.
\emph{Partitioned systems}~\cite{huang2020tidb,yang2022oceanbase,song2025perseus,corbett2012spanner} also scale writes: Spanner~\cite{corbett2012spanner,spanner_col2026} provides strict serializability (external consistency) and fresh columnar reads, with GoogleSQL or a partial PostgreSQL dialect; TiDB~\cite{huang2020tidb} and OceanBase~\cite{yang2022oceanbase,oceanbase2026} offer at most snapshot isolation and implement their own MySQL-compatible SQL layer from scratch; and Perseus~\cite{song2025perseus} relaxes real-time order across unrelated read-only queries (RSS) over deterministic stored procedures.

We present Helios (Fig.~\ref{fig:arch}), a disaggregated HTAP system in which multiple unmodified MySQL \emph{query nodes} execute SQL over one shared \emph{storage server} holding all data and ordering commits.
In-memory storage and concurrency control run fast enough that SQL query processing dominates transaction CPU (${\sim}7\times$ storage CPU on 1,024-warehouse TPC-C), so adding query nodes scales read-write throughput without partitioning tables.
Each query node's plugin extracts statement-level \emph{read plans} from MySQL's query plans, resolving dependent lookups in one RPC instead of per-row RPCs, while storage validates transactions at commit time with epoch-based optimistic concurrency control (OCC)~\cite{tu2013silo} for strict serializability without two-phase commit or synchronized clocks.

Helios keeps one PAX layout~\cite{ailamaki2001pax} per table, supporting in-place row updates and columnar DuckDB~\cite{raasveldt2019duckdb} scans.
Instead of saving an old version on every update as multi-version concurrency control does~\cite{neumann2015hyper}, writers save before-images as \emph{epoch images} only while an analytical query is active, giving queries a fresh, consistent view of the data under strict serializability.
DuckDB scans PAX in place on storage or, under heavy analytical demand, runs on analytical query nodes over incrementally updated PAX copies, and Raft~\cite{ongaro2014thesis} replicates updates to Raft followers for failover without stale reads.

\section{System Design}

Each query node (Fig.~\ref{fig:arch}) runs unmodified MySQL~8.0.43 with one plugin library implementing MySQL's storage engine and secondary engine interfaces (multi-statement transactions use the storage engine; standalone analytical queries offload to the secondary engine).
Every query node runs read-write transactions; for OLTP, query nodes hold only client sessions, table definitions, and per-transaction state without caching rows across transactions, so adding nodes scales SQL compute without cross-node cache coherence.
One shared storage server holds the catalog, Masstree indexes~\cite{mao2012masstree}, and single-version PAX tables~\cite{ailamaki2001pax}; it logs committed updates to disk (WAL).

\subsection{Optimistic Transactions}

Execution and storage run on separate nodes without a shared lock table, so transactions execute optimistically on query nodes and the storage server validates them at commit time~\cite{tu2013silo}.
Single-node Silo stores memory pointers in its read set to recheck each record's 64-bit \emph{TID word} (last writer's transaction ID and status bits) and checks node-set versions for scans, but memory pointers cannot cross RPCs.
Instead, query nodes record each consumed point read (including \emph{absent reads} when a lookup finds no row) by table, key, and observed TID word in a \emph{read set}, and record scan bounds, direction, limit, and returned keys in a \emph{range read set}.
Writes stay in a local \emph{write buffer} merged into the transaction's later reads.

The storage server keeps no transaction state between RPCs; commit takes one RPC carrying both read sets and the \emph{write set}.
The server locks write-set records, reads its periodically advancing \emph{global epoch} $E$ as the \emph{commit epoch} $e_c$, looks up each read-set key again in Masstree to verify that no other transaction holds its lock and its TID word is unchanged (for a primary-key read of named columns, that those columns are unchanged), and rescans each recorded range to verify its keys and TID words (\emph{range revalidation}).
On success, it installs writes with a new TID in $e_c$ and replies once they are durable.

\begin{figure*}[t]
  \centering
  \begin{minipage}[t]{0.36\textwidth}
    \centering
    \includegraphics[width=\linewidth]{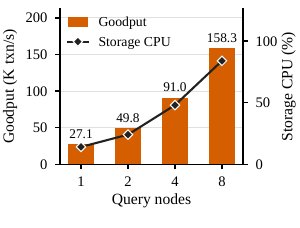}\\[-3pt]
    {\small (a) TPC-C, 1,024 warehouses}
  \end{minipage}\hspace{0.035\textwidth}
  \begin{minipage}[t]{0.55\textwidth}
    \centering
    \includegraphics[width=\linewidth]{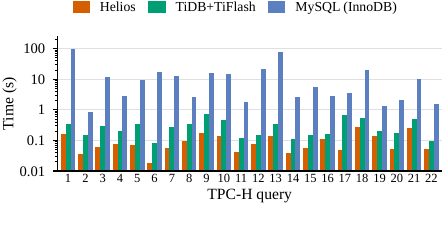}\\[-3pt]
    {\small (b) TPC-H SF~10 on one \texttt{r6id.16xlarge}}
  \end{minipage}
  \caption{Evaluation on AWS EC2: (a)~peak goodput (bars) and storage CPU use (line) across 1 to 8 query nodes; (b)~median time of each query (log scale).}
  \label{fig:eval}
\end{figure*}

\subsection{Read-Plan Prefetch}

MySQL's executor assumes an in-process storage engine and fetches one row per handler call, so mapping each call to a synchronous RPC incurs per-row round trips, and simple batching fails on joins whose inner lookup keys depend on outer rows not yet returned.
On a statement's first table access, Helios compiles the scans, index lookups, and cross-step key dependencies in MySQL's chosen execution plan into a \emph{read plan} sent in one RPC.
The storage server extracts inner lookup keys from outer rows to resolve all steps in one round trip while leaving filtering, aggregation, and sorting to MySQL.
MySQL may discard prefetched rows via residual predicates or limits, so Helios adds rows and ranges to read sets only as MySQL consumes them, avoiding needless aborts.

\subsection{PAX Analytics and Placement}

To serve row operations and columnar scans without separate stores, the storage server divides each table into fixed-size \emph{PAX groups}~\cite{ailamaki2001pax}, storing each column contiguously within a group as a \emph{strip}.
Each row is addressed by its group and \emph{slot} within the group, so Masstree maps primary keys directly to group slots for in-place OLTP updates while DuckDB~\cite{raasveldt2019duckdb} scans only referenced strips.
If DuckDB scanned PAX directly during in-place updates, a query could observe partial commits, whereas maintaining multi-version concurrency control (MVCC) continuously costs HyPer ${\sim}20\%$ of its TPC-C throughput even without analytics~\cite{neumann2015hyper}.
Helios instead preserves old versions on demand~\cite{nguyen2027svcc}: each analytical query opens a \emph{read view} at \emph{snapshot epoch} $se \leftarrow E$ (current global epoch) and waits at a \emph{read view fence} until $E \ge se + 2$, when all commits with $e_c \le se$ have finished installing because $E$ cannot pass $e_c + 1$ during installation.
Only while a read view is open do writers with $e_c > se$ save a slot's prior value as an \emph{epoch image} before mutating it; scans read a slot's epoch image for $se$ where one exists and its live value otherwise, and images unneeded by any open view are reclaimed as views close.

Through the secondary-engine interface, Helios translates MySQL's resolved query tree for DuckDB under two selectable \emph{placements} (where DuckDB runs).
When storage CPUs have headroom, \emph{storage-side execution} scans PAX groups in place without data transfer.
Unlike OLTP transactions, which access unpredictable keys and validate against the latest state, an analytical query reads a fixed epoch $se$; when analytical demand grows, \emph{query-node execution} therefore maintains a local PAX copy by tracking its last synced epoch, opening a read view at $se$, and fetching only changed PAX groups and slots.

\subsection{WAL Replication}

To avoid a single point of failure on storage, one leader and $2f$ Raft followers form a $(2f+1)$-node Raft group~\cite{ongaro2014thesis} tolerating $f$ failures.
Followers apply committed log entries in memory without serving client reads; to prevent a deposed leader unaware of a newer leader from serving stale state across a partition, the leader confirms leadership via a quorum heartbeat (\emph{ReadIndex}~\cite{ongaro2014thesis}) before acknowledging read-only commits, and an analytical query replies only after a quorum has logged its snapshot epoch.

\subsection{Strict Serializability}

Committed transactions and analytical queries satisfy strict serializability~\cite{papadimitriou1979serializability}.
A transaction's serialization point is when the leader reads $E$ as $e_c$ after locking its write set, if any; key and range revalidation shows that its reads still hold at that moment~\cite{tu2013silo}, and replying after installation and WAL durability orders later transactions after it without synchronized clocks.
An analytical query at snapshot epoch $se$ serializes after all commits with $e_c \le se$ and before all with $e_c > se$: commits acknowledged before the query starts have $e_c \le se$, while replying after $E \ge se + 2$ ensures any later transaction or unrelated query obtains $e_c > se$ or $se' > se$, preserving real-time order across reads too (unlike RSS~\cite{song2025perseus}).

\begin{figure*}[t]
  \centering
  \includegraphics[width=1.00\textwidth]{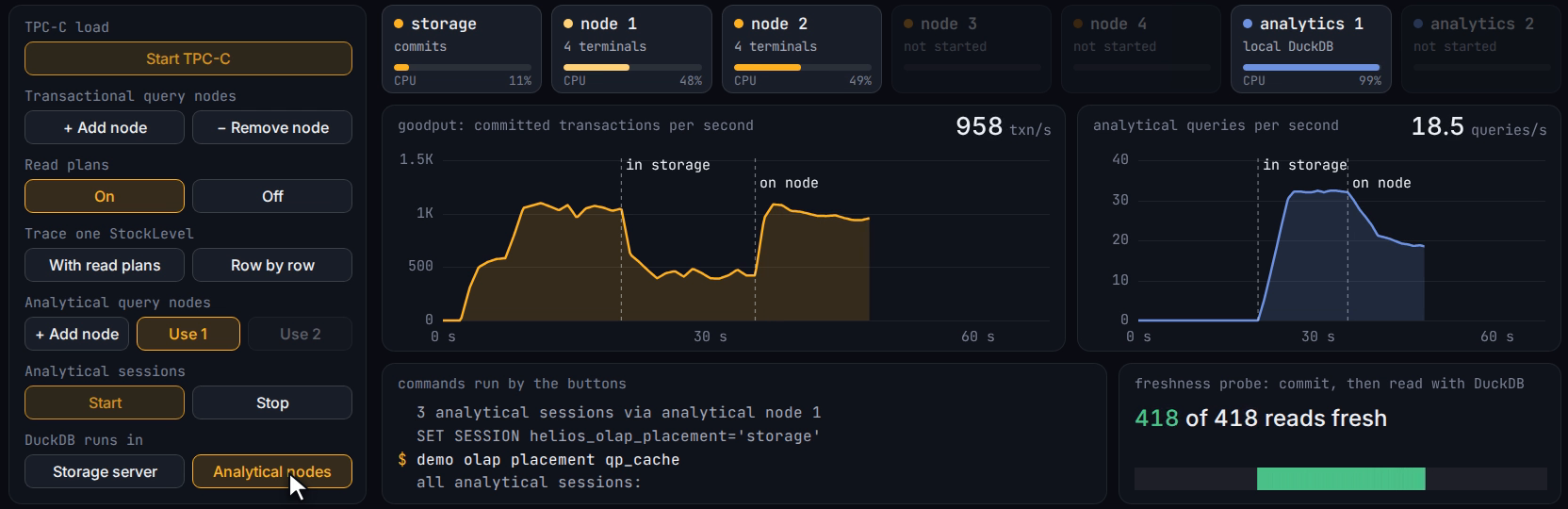}
  \caption{Demo dashboard in scenario~(2), right after DuckDB moves from the storage server to an analytical query node: storage CPU falls, TPC-C goodput rises, and every freshness-probe read returns the value just committed.}
  \label{fig:dash}
\end{figure*}
\section{Evaluation}\label{sec:eval}

Unless noted, runs use AWS EC2, \texttt{SERIALIZABLE} OLTP isolation, one run per point, a WAL sync before each commit acknowledgment, and zero-think-time BenchBase~\cite{difallah2013oltpbench}.\footnote{\small MySQL reports a transaction that fails Helios's commit-time validation as error 1180, which BenchBase does not retry (it retries the deadlock error 1213); we patch BenchBase to also retry error 1180.}
InnoDB baselines run on the same unmodified \texttt{mysqld} (two-phase locking under \texttt{SERIALIZABLE}, syncing redo log and binlog).

\addvspace{\smallskipamount}\noindent\textbf{OLTP.}\par\nobreak\noindent
On one \texttt{r7i.16xlarge} (64~vCPUs), colocated Helios reaches 22,949~txn/s on 1,024-warehouse TPC-C, $1.14\times$ InnoDB, and read plans cut \texttt{StockLevel} RPCs per transaction from 199.5 to 3.0 (local trace, 1 warehouse, 1 terminal).
Across 1 to 8 \texttt{r7i.16xlarge} query nodes over one \texttt{r7i.16xlarge} storage server (Fig.~\ref{fig:eval}(a)), peak goodput grows from 27,137 to 158,317~txn/s ($5.83\times$): query nodes spend ${\sim}2.2$~vCPU-ms per commit vs.\ 0.31 to 0.34 on storage, whose CPU reaches 84\% at eight nodes (15.8 OCC retries per 100 commits).

\addvspace{\smallskipamount}\noindent\textbf{Analytics.}\par\nobreak\noindent
On TPC-H SF~10 without OLTP load (\texttt{r6id.16xlarge}, median of three warm runs per query; one run for InnoDB Q1 and Q13; Fig.~\ref{fig:eval}(b)), the 22 queries sum to 2.18~s with storage-side execution, $2.9\times$ faster than TiDB~v8.5.8 with TiFlash on an identical single machine (6.40~s) and faster on every query ($1.4\times$ to $13.4\times$), and $155\times$ faster than single-threaded InnoDB (338.93~s).

\addvspace{\smallskipamount}\noindent\textbf{Replication and failover.}\par\nobreak\noindent
With four MySQL query nodes over a 3-node Raft storage group ($f = 1$, \texttt{c6i}), replication lowers 128-warehouse TPC-C goodput by at most 2.5\% and read-only YCSB throughput by 5.1\% to 14.4\%.
After \texttt{SIGKILL} of the leader under 64 YCSB-A clients calling the storage servers directly, commit acknowledgments resume after 69 to 306~ms (50 to 150~ms election timeouts), with zero lost commits and zero stale~reads.

\section{Demonstration}

Attendees drive a live Helios cluster on AWS EC2 from the dashboard in Fig.~\ref{fig:dash}: buttons on the left run cluster commands, and panels show per-node CPU, the MySQL commit rate, the analytical query rate, the commands run, and a freshness probe.

\addvspace{\smallskipamount}\noindent\textbf{(1)~Query-node scaling and read plans.}\par\nobreak\noindent
Under \mbox{TPC-C}, attendees add and remove transactional query nodes and watch the commit rate rise with node count.
They trace one \texttt{StockLevel} with read plans and row by row to compare RPC counts, and turning read plans off lowers the commit rate.

\addvspace{\smallskipamount}\noindent\textbf{(2)~Analytical placement and freshness.}\par\nobreak\noindent
Under TPC-C, attendees start sessions running CH-benCHmark~\cite{cole2011chbenchmark} queries with DuckDB in storage and watch storage CPU saturate and the commit rate fall; switching DuckDB to analytical query nodes raises the commit rate (Fig.~\ref{fig:dash}), and a second analytical query node raises the query rate.
Throughout, the freshness probe commits an update on a query node and immediately reads it back through DuckDB; every read returns the value just committed, under either placement.

\addvspace{\smallskipamount}\noindent\textbf{(3)~Raft leader failover.}\par\nobreak\noindent
Under a YCSB-A load sent directly to storage, attendees kill the Raft storage leader and watch a follower take over; commits resume within a third of a second with no lost commits and no stale reads (Section~\ref{sec:eval}).

\section{Conclusion}

Helios scales OLTP and OLAP over unmodified MySQL query nodes, keeping transactions and analytical queries strictly serializable and fresh with read plans, epoch-based OCC, on-demand epoch images, two DuckDB placements, and Raft.

{\centering\addvspace{3pt}\fbox{\textbf{\href{https://github.com/Noxy3301/helios}{github.com/Noxy3301/helios}}}\par}

\begin{acks}
This paper is based on results obtained from the project ``Research and Development Project of the Enhanced Infrastructures for Post-5G Information and Communication Systems'' (JPNP20017 and JPNP25014) by the New Energy and Industrial Technology Development Organization (NEDO), and from JSPS KAKENHI (25H00446), JST CREST (JPMJCR24R4), JST CRONOS (JPMJCS26K2), SECOM Science and Technology Foundation, JST COI-NEXT SQAI (JPMJPF2221), and JST Moonshot R\&D \mbox{(JPMJMS2215)}.
The authors used Claude, Codex, and Gemini to draft and edit all sections of this paper and verified all content.

\end{acks}

\pdfbookmark[1]{References}{refs}
\bibliographystyle{IEEEtran}
\bibliography{refs}

\end{document}